\documentclass[aps,pre,groupedaddress,twocolumn,longbibliography]{revtex4-2}

\usepackage{amsmath}
\usepackage{graphicx}
\usepackage{hyperref}
\usepackage{xcolor}

\begin{document}

\title{Effectively one-dimensional streamers in nitrogen and air}

\author{Patrick P. Potts}
\email[]{patrick.potts@ch.abb.com}
\author{Eduardo Cuervo Reyes}
\author{Edgar A. Engel}

\affiliation{ABB Corporate Research, Segelhofstrasse 1K, 5405 Baden-Dättwil, Switzerland}

\date{\today}

\begin{abstract}
We investigate effectively one-dimensional streamers by analyzing planar and spherically symmetric reductions of the three-dimensional fluid dynamics problem. For spherical streamers, a constant voltage results in an enhanced field ahead of the charge front, a crucial feature of positive streamers in air that allows them to propagate into regions where the electric field is below the intrinsic dielectric withstand. We consider streamers in nitrogen, where photoionization can be neglected, as well as in air, where diffusion is reduced. While positive streamers propagate in nitrogen due to diffusion, both photoionization as well as field enhancement is required for propagation in air. Our results illustrate that spherical streamers provide a one-dimensional model system that captures the relevant features of positive streamers in air while remaining a solution to the three-dimensional fluid dynamics problem.
\end{abstract}

\maketitle

\section{Introduction}
\label{sec:intro}

Under strong electric fields, gases can ionize, which results in a variety of discharge phenomena~\cite{Raizer:book}. Streamers, fast-moving ionization fronts that form filamentary structures, are precursors of sparks and lightning~\cite{Nijdam:2020, Zhao:2025,Ebert:2011}. They can have negative or positive polarity, depending on the charge of the ionization front, which determines their direction of propagation with respect to the electric field. Positive streamers typically propagate at lower electric fields than negative streamers in air~\cite{Briels:2008}. They are therefore often responsible for the discharges that occur in nature, such as lightning, or in electrical devices such as circuit breakers. At the same time, positive streamers are notoriously more difficult to describe than negative streamers.

Streamers can form when the electric field imparts free electrons with sufficient kinetic energy to produce more free electrons through ionization, notably upon impact with gas molecules, resulting in an electron avalanche. Once an avalanche is big enough, a filamentary streamer may form, screening the field on the interior and enhancing it at the charged front. This enhancement allows streamers to sustain themselves~\cite{Nijdam:2020,Zhao:2025} in subcritial Laplacian electrode fields. For negative streamers, electrons move in the same direction as the streamer. For positive streamers however, electrons move in the opposite direction. Therefore, free electrons must be present in front of the streamer. They can either get there by diffusion, or by photoionization, where photons emitted from the charge front ionize gas molecules ahead of the streamer. These electrons are then accelerated toward the streamer, producing more electrons through impact ionization and leaving behind positive space charge, which drives the streamer's propagation. This way of propagation, where electrons move in the opposite way of the streamer, complicates the theoretical description of positive streamers.

Theoretically, streamers can be described by fluid models, where electron and ion distributions are described as continuous densities. Fluid models have shown good agreement with experiments~\cite{Pancheshnyi:2005,Li:2021,Wang:2023,Guo:2025} and they are amenable to analytical approximations. 
In a seminal work, Ebert, van Saarloos, and Caroli~\cite{Ebert:1997} derived analytical expressions for the velocity of streamers.They considered planar streamers, i.e., infinitely wide streamers that are translationally invariant in the $y-z$ plane and propagate in the $x$ direction. 
The analytical expressions found in Ref.~\cite{Ebert:1997} are successfully employed to describe the velocity of negative filamentary streamers~\cite{Luque:2008,Li:2012}, and their results underlie the moving-boundary approximation~\cite{Brau:2008,Brau:2008b,Brau:2009,Ebert:2011}, a simplified model for describing negative streamers. Unfortunately, the same model is not applicable for positive streamers~\cite{Ebert:2000}. 
For recent developments on simplifying models for positive streamers, see Refs.~\cite{Lehtinen:2021,Lehtinen:2021b,Bouwman:2023,Bouwman:2025}. 
Real (filamentary) positive streamers do not seem to propagate at the velocities predicted for planar streamers. This is likely because the analysis in Ref.~\cite{Ebert:1997} lacks two important features of positive streamers in air: first, photoionization is not taken into account. Second, the planar geometry does not result in the characteristic field enhancement of streamers.

Here we include these features, while retaining the simplicity of a one-dimensional model, by considering spherical as well as planar streamers. 
Crucially, spherical streamers with rotational symmetry around the origin produce an electric field enhancement at their front, allowing us to investigate the relevant features of streamers in air in a one-dimensional model. We investigate the propagation of streamers in both air and nitrogen. For nitrogen, we find that positive streamers propagate due to electron diffusion. This does not happen in air, since diffusion is strongly suppressed. Instead, positive streamers require both field enhancement and photoionization to propagate. We find that just like filamentary streamers, spherical streamers can propagate into regions where the background field is below the intrinsic dielectric withstand.

The rest of the paper is structured as follows. In Sec.~\ref{sec:1dstreamers}, we introduce the two one-dimensional models. Section \ref{sec:velocities} derives analytical velocities for planar streamers in the absence of photoionization, following Ref.~\cite{Ebert:1997}. In Secs.~\ref{sec:nitrogen} and \ref{sec:air}, we provide results for nitrogen and air respectively, before we conclude in Sec.~\ref{sec:conclusions}. The numerical implementation of the one-dimensional models is discussed in App.~\ref{app:numerics}.

\section{Effectively one-dimensional streamers}
\label{sec:1dstreamers}

As a starting point, we consider the fluid model of Ref.~\cite{Bagheri:2018} (for a more refined model including detailed reaction rates in air, see Ref.~\cite{Francisco:2021a})
\begin{equation}
\begin{aligned}
\label{eq:fluidmodel}
    \partial_t n_{\rm e}(\boldsymbol{r}) = &{\nabla}\cdot \left[\boldsymbol v_{\rm d}(\boldsymbol E) n_{\rm e}(\boldsymbol{r})+D(|\boldsymbol E|){\nabla}n_{\rm e}(\boldsymbol r)\right]\\&+\bar{\alpha}(|\boldsymbol E|)|\boldsymbol v_{\rm d}(\boldsymbol{E})| n_{\rm e}(\boldsymbol r)+S_{\rm ph}(\boldsymbol r),\\
    \partial_t n_{\rm i}(\boldsymbol{r}) = &\bar{\alpha}(|\boldsymbol E|)|\boldsymbol v_{\rm d}(\boldsymbol{E})|n_{\rm e}(\boldsymbol r)+S_{\rm ph}(\boldsymbol r),
\end{aligned}
\end{equation}
where $n_{\rm e}$ and $n_{\rm i}$ are the electron and ion density respectively. The first line denotes drift and diffusion of electrons, where $\boldsymbol{v}_{\rm d}(\boldsymbol{E}) = \mu(|\boldsymbol E|)\boldsymbol{E}$ denotes the drift velocity with mobility $\mu$ and $D$ is the diffusion coefficient of electrons. Note that with our sign convention, electrons drift at velocity $-\boldsymbol{v}_{\rm d}(\boldsymbol{E})$, opposite to the direction of the electric field. The second line of Eq.~\eqref{eq:fluidmodel} describes ionization and attachment. The first term captures impact ionization ($\alpha$) and attachment ($\eta$) through the effective ionization coefficient $\bar{\alpha} = \alpha-\eta$. The second term describes the non-local photoionization process. Following Ref.~\cite{Luque:2007}, we use
\begin{equation}
\label{eq:photoion}
\begin{aligned}
    S_{\rm ph}(\boldsymbol r) = &\frac{p_{\rm q}}{p+p_{\rm q}}\int \frac{d{\boldsymbol r'}}{4\pi} \alpha(|\boldsymbol E'|)|\boldsymbol v_{\rm d}(\boldsymbol{E}')|n_{\rm e}(\boldsymbol r')\\&\times\sum_j \frac{\tilde{A}_je^{-\frac{|\boldsymbol r-\boldsymbol r'|}{\tilde{\lambda}_j}}}{|\boldsymbol r-\boldsymbol r'|},
    \end{aligned}
\end{equation}
where $\boldsymbol{E}'=\boldsymbol{E}(\boldsymbol r')$, $p$ denotes pressure, and $p_{\rm q}$ is the quenching pressure, at which spontaneous radiative decay and collisional de-excitation (i.e. quenching) of the excited state are equally probable. The parameters $\tilde{A}_j$ and $\tilde{\lambda}_j$, characterize the space-dependence of the photoionization. We note that alternate photoionization models~\cite{Zheleznyak:1982,Bourdon:2007} have been shown to yield similar results~\cite{Wormeester:2010}.

The electric field is obtained in the electro-static approximation by $\boldsymbol{E} = -\nabla \phi(\boldsymbol r)$ and the electric potential is obtained from Poisson's equation
\begin{equation}
\label{eq:poisson}
    \nabla^2\phi(\boldsymbol r) = -\frac{\mathrm{e}}{\epsilon_0}q(\boldsymbol r)= -\frac{\mathrm{e}}{\epsilon_0}[n_{\rm i}(\boldsymbol r)-n_{\rm e}(\boldsymbol r)],
\end{equation}
with the appropriate boundary conditions reflected by the device geometry. Note that $\mathrm{e}$ is the absolute value of the elementary charge.

We now consider two idealized scenarios where Eq.~\eqref{eq:fluidmodel} becomes effectively one-dimensional: Planar streamers and spherical streamers.

\subsection{Planar streamers}
\label{sec:planar}
Following Ref.~\cite{Ebert:1997}, we first consider a planar streamer front that has translational invariance in the $y-z$ plane and propagates along the electric field in the $x$ direction. We therefore have $n_{\rm e}(\boldsymbol{r}) = n_{\rm e}(x)$, $n_{\rm i}(\boldsymbol{r}) = n_{\rm i}(x)$, and $\boldsymbol{E}(\boldsymbol{r})=E(x)\hat{\boldsymbol{x}}$, $\boldsymbol v_{\rm d}(\boldsymbol{E})=v_{\rm d}(E)\hat{\boldsymbol{x}}$, where $\hat{\boldsymbol{x}}$ is the unit vector pointing in $x$-direction. In this case, Eq.~\eqref{eq:fluidmodel} reduces to
\begin{equation}
    \label{eq:fluidmodel_planar}
    \begin{aligned}
    \partial_t q(x) = &-\partial_x\left[v_{\rm d}(E)n_{\rm e}(x)+D(E)\partial_xn_{\rm e}(x)\right],\\
     \partial_t n_{\rm i}(x) =&\bar{\alpha}(E)|v_{\rm d}(E)|n_{\rm e}(x)+S_{\rm pp}(x),
    \end{aligned}
\end{equation}
where $q(x)=n_{\rm i}(x)-n_{\rm e}(x)$ and the photoionization reads
\begin{equation}
    \label{eq:photoion_planar}
    \begin{aligned}
    S_{\rm pp}(x)= &\frac{p_{\rm q}}{p+p_{\rm q}}\int dx'\alpha(E')|v_{\rm d}(E')|n_{\rm e}(x')\\& \times\sum_j \frac{\tilde{A}_j}{2}\tilde{\lambda}_je^{-\frac{|x-x'|}{\tilde{\lambda}_j}}.
    \end{aligned}
\end{equation}
For ease of notation, we use $\bar{\alpha}(E) = \bar{\alpha}(|E|)$ and $D(E) = D(|E|)$.

The electric field is determined by the one-dimensional Poisson equation [c.f. Eq.~\eqref{eq:poisson}]
\begin{equation}
\label{eq:dxe_planar}
    \partial_x E(x) =\frac{\mathrm{e}}{\epsilon_0}q(x),
\end{equation}
which has the solution
\begin{equation}
\label{eq:eplanar}
    E(x) =  E_0+\frac{\mathrm{e}}{\epsilon_0}\int_{x_0}^x dx'q(x').
\end{equation}
Here we consider a charge-neutral system, $\int dx q(x) = 0$, and $x_0$ is chosen far away from all charges such that $E(x_0)=E_0$ is the background field.
We consider the scenario where a voltage is applied between $x_{\rm min}$ and $x_{\rm max}$ which enforces
\begin{equation}
\label{eq:planarvoltage}
    V = \int_{x_{\rm min}}^{x_{\rm max}}dx E(x).
\end{equation}
Taking $x_{\rm max}-x_{\rm min}\rightarrow \infty$ then ensures that $E_0 \rightarrow V / (x_{\rm max}-x_{\rm min})$ is time-independent since any finite charge density $q$ does not notably contribute to the integral in Eq.~\eqref{eq:planarvoltage} (note that maintaining a finite field $E_0$ requires $V\rightarrow \infty$). This prevents the buildup of a field enhancement ahead of the charge front. To illustrate this, we consider a charge distribution with a finite support and an overall charge-neutral system, such that
\begin{equation}
	\int_{x_{\rm L}}^{x_{\rm R}} dx q(x) = 0,
\end{equation}
with $q(x) = 0$ when $x$ is outside the region $[x_{\rm L},x_{\rm R}]$. In this case Eq.~\eqref{eq:eplanar}, directly implies that $E(x) = E_0$ for all $x$ outside the region $[x_{\rm L},x_{\rm R}]$.

\subsection{Spherical streamers}
\label{sec:spherical}
As a second effectively one-dimensional scenario, we consider a spherical streamer front, for which all relevant quantities have spherical symmetry and the electric field points in the radial direction. We therefore have $n_{\rm e}(\boldsymbol{r}) = n_{\rm e}(r)$, $n_{\rm i}(\boldsymbol{r}) = n_{\rm i}(r)$, and $\boldsymbol{E}(\boldsymbol{r})=E(r)\hat{r}$ and $\boldsymbol{v}_{\rm d}(\boldsymbol{r})=v_{\rm d}(r)\hat{\boldsymbol{r}}$, where $\hat{\boldsymbol{r}}$ is the unit vector pointing in the radial (outward) direction. In this case, Eq.~\eqref{eq:fluidmodel} reduces to
\begin{equation}
\label{eq:fluidmodel_spherical}
    \begin{aligned}
    \partial_t q(r) = &-\frac{1}{r^2}\partial_rr^2\left[v_{\rm d}(E)n_{\rm e}(r)+D(E)\partial_rn_{\rm e}(r)\right],\\
    \partial_t n_{\rm i}(r) = &\bar{\alpha}(E)|v_{\rm d}(E)|n_{\rm e}(r)+S_{\rm sp}(r),
    \end{aligned}
\end{equation}
with the photoionization
\begin{equation}
    \label{eq:photoion_spherical}
    \begin{aligned}
   S_{\rm sp}(r) =& \frac{p_{\rm q}}{p+p_{\rm q}}\int dr'\,r'\alpha(E')|v_{\rm d}(E')|n_{\rm e}(r')\\&\times\sum_j\frac{\tilde{A}_j\tilde{\lambda}_j}{2r} \left(e^{-\frac{|r-r'|}{\tilde{\lambda}_j}}-e^{-\frac{(r+r')}{\tilde{\lambda}_j}}\right).
   \end{aligned}
\end{equation}

The Poisson equation reduces to
\begin{equation}
\label{eq:poisson_spherical}
    \frac{1}{r^2}\partial_r r^2E(r) = \frac{\mathrm{e}}{\epsilon_0}q(r),
\end{equation}
which is solved by
\begin{equation}
	\label{eq:espherical}
    E(r) = \frac{c_0}{r^2}+\frac{\mathrm{e}}{\epsilon_0}\frac{1}{r^2}\int_0^r dr' (r')^2q(r').
\end{equation}
In the spherical scenario, we consider a spherical electrode with radius $r_{\rm min}$, at a constant potential, which implies
\begin{equation}
    V = \int_{r_{\rm min}}^\infty drE(r) ,
\end{equation}
resulting in
\begin{equation}
    c_0 = r_{\rm min}V-\frac{e}{\epsilon_0}\int_{r_{\rm min}}^\infty dr\frac{ r_{\rm min}}{r^2}\int_0^r dr' (r')^2q(r').
\end{equation}
In contrast to planar streamers, $c_0$ is affected by the charge density, making $c_0$ a time-dependent quantity. As we will see, this allows for field enhancement ahead of the charge front.
    
\section{Analytical streamer velocities}
\label{sec:velocities}
For planar streamers without photoionization, analytical expressions for the velocity of streamers can be found by assuming stationarity in a co-moving reference frame and considering the asymptotic shape of the electron density ahead of the streamer~\cite{Ebert:1997}. Here we reproduce the results of Ref.~\cite{Ebert:1997} following a slightly more general derivation by keeping drift velocity and diffusion constant arbitrary functions of the electric field.  

We start by transforming into a co-moving frame by introducing the coordinates $\xi = x-vt$ and $\tau = t$, where $v$ denotes the streamer velocity. Since we take the background field to point in the positive $x$-direction, positive (negative) streamers propagate with $v>0$ ($v<0$). In the co-moving frame, Eq.~\eqref{eq:fluidmodel_planar} becomes
\begin{equation}
    \label{eq:fluidmodel_comoving}
    \begin{aligned}
    \partial_\tau q(\xi) = &v\partial_\xi q(\xi)-\partial_\xi\left[v_{\rm d}(E)n_{\rm e}(\xi)+D(E)\partial_\xi n_{\rm e}(\xi)\right],\\
     \partial_\tau n_{\rm i}(\xi) =&v\partial_\xi n_{\rm i}(\xi)+\bar{\alpha}(E)|v_{\rm d}(E)|n_{\rm e}(\xi)+S_{\rm pp}(\xi).
    \end{aligned}
\end{equation}
We now assume the streamer to be stationary in this frame, i.e., $\partial_\tau q(\xi)=\partial_\tau n_{\rm i}(\xi)=0$. There are two trivial families of stationary solutions. Either the electric field is constant $\partial_\xi E = 0$ and the particle densities vanish $n_{\rm e}(\xi) = n_{\rm i}(\xi) = 0$, or the electric field vanishes $E=0$ and the particle densities are constant $\partial_\xi n_{\rm e}(\xi) = \partial_\xi n_{\rm i}(\xi) = 0$. To describe streamers propagating with velocity $v$, we are interested in the scenario where we have one type of solution for $\xi\rightarrow\infty$ and the other for $\xi\rightarrow -\infty$.
For a positive charge front, where the streamer propagates towards larger $\xi$ ($v>0$), we then have 
\begin{equation}
\label{eq:boundary_p}
    n_{\rm i}(\infty)=n_{\rm e}(\infty)=0,\hspace{.3cm}n_{\rm i}(-\infty)=n_{\rm e}(-\infty)=\bar{n}_+,
\end{equation}
where $\bar{n}_+$ is the electron density in the streamer channel which is charge neutral. The region where $n_{\rm e}$ goes from $\bar{n}_+$ to zero is what we refer to as the charge front. 
Similarly, for a negative streamer with $v<0$ we have
\begin{equation}
\label{eq:boundary_n}
    n_{\rm i}(\infty)=n_{\rm e}(\infty)=\bar{n}_-,\hspace{.3cm}n_{\rm i}(-\infty)=n_{\rm e}(-\infty)=0.
\end{equation}
From Eq.~\eqref{eq:fluidmodel_comoving}, we find with $\partial_\tau q(\xi)=0$
\begin{equation}
\label{eq:vq}
    vq(\xi) = v_{\rm d}(E)n_{\rm e}(\xi)+D(E)\partial_\xi n_{\rm e}(\xi),
\end{equation}
note that $q(\xi) = 0$ for $|\xi|\rightarrow\infty$ due to Eqs.~\eqref{eq:boundary_p} and \eqref{eq:boundary_n}.

To obtain analytical expressions for the streamer velocities, we neglect photoionization, $S_{\rm pp}=0$, and we assume the asymptotic shape of the charge density to be exponential (with $\xi\rightarrow\pm\infty$ for positive and negative streamers respectively)
\begin{equation}
\label{eq:neexp}
    n_{\rm e}(\xi) = Ae^{-\lambda\xi},
\end{equation}
where $\lambda >0$ ($\lambda<0$) for positive (negative) streamers. For the charge, we then find through Eq.~\eqref{eq:vq}
\begin{equation}
\label{eq:qexp}
    q(\xi) = Ae^{-\lambda\xi}\frac{1}{v}[v_{\rm d}(E_0)-\lambda D(E_0)].
\end{equation}
Here we replaced $E$ with $E_0$ in the arguments of $v_{\rm d}$ and $D$ because we consider positions ahead of the streamer. In fact, since $\partial_\xi f(E)=(\mathrm{e}/\epsilon_0)q(\xi)\partial_Ef(E)\propto \exp(-\lambda\xi)$, we can neglect the $\xi$-dependence of $v_{\rm d}$ and $D$
 in the asymptotic limit of Eq.~\eqref{eq:fluidmodel_comoving}.

 In the limit $\xi\rightarrow\infty$, we then find from Eqs.~\eqref{eq:fluidmodel_comoving} (setting $S_{\rm pp}=0$),
 \begin{equation}
 \begin{aligned}
     \partial_\tau n_{\rm e}(\xi) =& \left[v+v_{\rm d}(E_0)\right]\partial_\xi n_{\rm e}(\xi)+D(E_0)\partial_\xi^2 n_{\rm e}(\xi)\\&+\bar{\alpha}(E_0)|v_{\rm d}(E_0)|n_{\rm e}(\xi)=0.
     \end{aligned}
 \end{equation}
 Inserting Eq.~\eqref{eq:neexp} produces the quadratic equation
 \begin{equation}
     \lambda^2D(E_0) -\lambda\left[v+v_{\rm d}(E_0)\right]+\bar{\alpha}(E_0)|v_{\rm d}(E_0)|= 0,
 \end{equation}
 which has the two solutions
 \begin{equation}
 \label{eq:lampm}
     \lambda_{\pm} = \frac{v+v_{\rm d}}{2D}\pm\frac{1}{2D}\sqrt{(v+v_{\rm d})^2-4D\bar{\alpha}|v_{\rm d}|)},
 \end{equation}
 where we dropped the $E_0$ arguments for ease of notation.

 As there are two solutions, the electron density takes on the form
 \begin{equation}
 \label{eq:nepm}
     n_{\rm e}(\xi) = A_+e^{-\lambda_+\xi}+A_-e^{-\lambda_-\xi}.
 \end{equation}
 However, in the asymptotic limit the more slowly decaying exponent dominates ($\lambda_-$ for positive, $\lambda_+$ for negative streamers), except if the corresponding prefactor, $A_+$ or $A_-$, vanishes.

 Since the electron density cannot take on imaginary values, allowed values of $\lambda_\pm$ have to be real. This is ensured as long as the term under the square bracket in Eq.~\eqref{eq:lampm} is positive
 \begin{equation}
     (v+v_{\rm d})^2>4D\bar{\alpha}|v_{\rm d}|.
 \end{equation}
This implies
\begin{equation}
\label{eq:ineqv}
    v\leq -v_{\rm d}-2\sqrt{D\bar{\alpha}|v_{\rm d}|},\hspace{.2cm} \text{or}\hspace{.2cm}v\geq -v_{\rm d}+2\sqrt{D\bar{\alpha}|v_{\rm d}|},
\end{equation}
where all field-dependent quantities are evaluated at $E_0$.

\subsection{Negative streamers}
Negative streamers require $v<0$ and $\lambda<0$. We note that this ensures that $q(\xi)<0$ asymptotically, c.f.~Eq.~\eqref{eq:qexp}. While the second inequality in Eq.~\eqref{eq:ineqv} allows for negative velocities, it can be shown that in this case, $\lambda_\pm > 0$. Thus, physical solutions for negative streamers need to obey the first inequality in Eq.~\eqref{eq:ineqv}. In agreement with Ref.~\cite{Ebert:1997}, we find numerically (see below, e.g. Fig.~\ref{fig:ebert_planar_sweep}) that for an initially localized charge distribution, the resulting velocity of the negative streamer equals the velocity with smallest magnitude allowed, i.e., 
\begin{equation}
\label{eq:vminus}
    v_- = -v_{\rm d}(E_0)-2\sqrt{|v_{\rm d}(E_0)|\bar{\alpha}(E_0)D(E_0)}.
\end{equation}
For this velocity, the charge front decays with
\begin{equation}
	\label{eq:lamneg}
    \lambda = -\sqrt{\frac{|v_{\rm d}(E_0)|\bar{\alpha}(E_0)}{D(E_0)}},
\end{equation}
which is the inverse of the geometric mean between the ionization length $1/\bar{\alpha}$ and the length $D/v_{\rm d}$. The latter is obtained by setting the characteristic diffusion length $L_D = \sqrt{D\tau}$ equal to the drift length $L_{\rm d}=v_{\rm d}\tau$. At $\tau = D/v_{\rm d}^2$, we find $L_D=L_{\rm d} = D/v_{\rm d}$.

\subsection{Positive streamers}
For positive streamers, the second inequality in Eq.~\eqref{eq:ineqv} applies. For sufficiently large $D$, positive streamers propagate at the smallest velocity allowed by Eq.~\eqref{eq:ineqv} just like for negative streamers~\cite{Ebert:1997}. We then find
\begin{equation}
\label{eq:vgreater}
    v_+^> = -v_{\rm d}(E_0)+2\sqrt{|v_{\rm d}(E_0)|\bar{\alpha}(E_0)D(E_0)},
\end{equation}
where the superscript indicates that this velocity applies at large $D$. In this case, $\lambda$ has the same magnitude as for negative streamers, see Eq.~\eqref{eq:lamneg} but with opposite sign.

We note that for large $D$, one may be tempted to find a bound on the velocity by assuming $q\geq 0$. However, for $D\geq |v_{\rm d}(E_0)|/\bar{\alpha}(E_0)$, Eq.~\eqref{eq:qexp} implies that the charge becomes negative as $\xi\rightarrow\infty$. Numerically, we indeed observe a small negative dip in $q$ at the streamer head, see Fig.~\ref{fig:ebert_planar_largeD} below.

\begin{figure*}
\centering
\includegraphics[width=\textwidth]{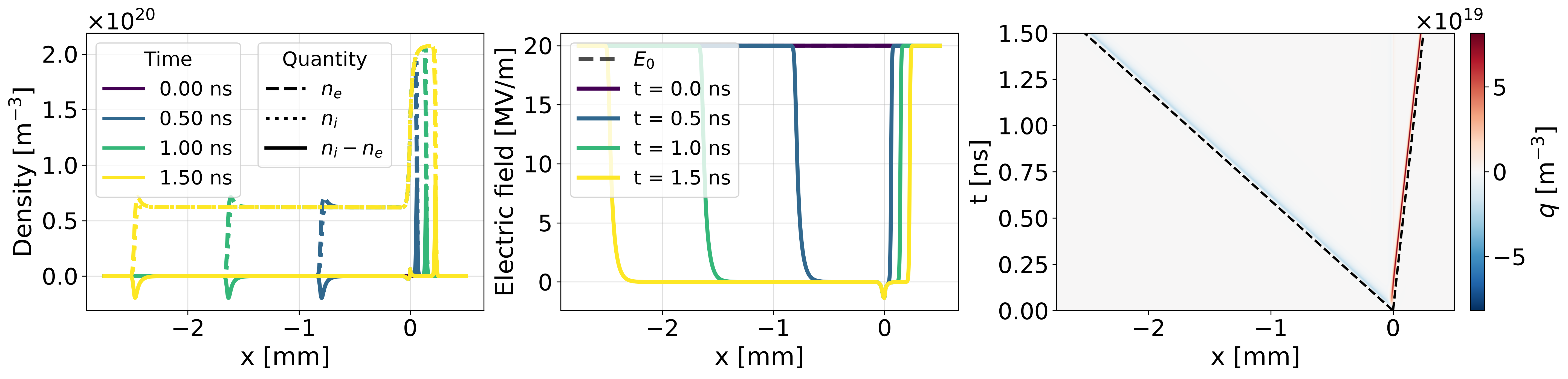}
\caption{\label{fig:ebert_planar} Planar streamers in nitrogen. 
Left panel: charge (solid), electron (dashed), and ion densities (dotted) for different times. Middle panel: Electric field for different times. Right panel: charge density as a function of time and space. Dashed lines illustrate the position of the charge fronts according to the analytical velocities in Eqs.~\eqref{eq:vminus} and \eqref{eq:vplus}. A positive and a negative charge front develop that move outwards with different velocities. Between the fronts, the electric field is screened. 
}
\end{figure*}

For $D<|v_{\rm d}|/(4\bar{\alpha})$, Eq.~\eqref{eq:vgreater} becomes negative. It can then no longer provide the velocity of positive streamers. Indeed, as $D$ is decreased, the positive charge front no longer propagates at velocity $v_+^>$, even before this velocity turns negative. 
In this regime, the velocity is determined by the condition $A_-=0$, such that the faster decaying exponent in Eq.~\eqref{eq:nepm} becomes relevant and we have $n_{\rm e}=A_+\exp(-\lambda_+\xi)$~\cite{Ebert:1997}. As the prefactors $A_\pm$ can only be determined by solving the full non-linear fluid-model equations, no analytic expression for the velocity is available in this regime. We can however make some progress by considering the small $D$ limit. To this end, we first re-write Eq.~\eqref{eq:fluidmodel_comoving} using $E$ as a coordinate
\begin{equation}
\begin{aligned}
    v\partial_Eq(E) &= \partial_E\left[v_{\rm d}(E)n_{\rm e}(E)+\frac{\mathrm{e}}{\epsilon_0}D(E)q(E)\partial_En_{\rm e}(E)\right],\\\partial_En_{\rm i}(E) &= -\bar{\alpha}(E)\frac{\epsilon_0|v_{\rm d}(E)|n_{\rm e}(E)}{\mathrm{e}vq(E)}.
    \end{aligned}
\end{equation}
Using these equations, together with $q(E)=n_{\rm i}(E)-n_{\rm e}(E)$, we find
\begin{equation}
\label{eq:deq}
    \frac{e}{\epsilon_0}\partial_Eq(E) = -\frac{v}{D(E)}+\frac{v_{\rm d}(E)n_{\rm e}(E)}{D(E)q(E)}-\frac{\bar{\alpha}(E)|v_{\rm d}(E)|n_{\rm e}(E)}{vq(E)}.
\end{equation}
For a positive streamer, $q(E)$ goes through a maximum as the field changes from $0$ to its background value $E_0$, see for instance Fig.~\ref{fig:ebert_planar}. At the maximum, the left-hand side of Eq.~\eqref{eq:deq} vanishes, resulting in a quadratic equation for $v$. Expanding the solution of this equation in $D$, we find in the low $D$ limit (considering the solution that vanishes as $D\rightarrow 0$)
\begin{equation}
\label{eq:vlesser}
    v^<_+ = \bar{\alpha}(\hat{E})D(\hat{E}),
\end{equation}
where $\hat{E}$ denotes the field at which $\partial_E q(E)=0$.

In case $q(E)$ is a symmetric function around its maximum, i.e., $q(\hat{E}-\varepsilon)=q(\hat{E}+\varepsilon)$, Eq.~\eqref{eq:eplanar} implies that $\hat{E}=E_0/2$. In Sec.~\ref{sec:nitrogen}, we will see an example where this is the case, however, it is not generally true.

With the small-$D$ solution $v_+^<$ in Eq.~\eqref{eq:vlesser} and the large-$D$ solution $v_+^>$ in Eq.~\eqref{eq:vgreater}, we can use the interpolation
\begin{equation}
    v_+ = \frac{v_+^<+v_+^>}{2}+\frac{1}{2}\sqrt{[v_+^<-v_+^>]^2+\epsilon^2},
    \label{eq:vplus}
\end{equation}
for arbitrary $D$, where $\epsilon$ is a smoothening parameter. For $\epsilon=0$, Eq.~\eqref{eq:vplus} reduces to $v_+ = \max(v_+^<,v_+^>)$. As shown in Fig.~\ref{fig:ebert_planar_sweep} below, Eq.~\eqref{eq:vplus} can provide an excellent approximation. If not stated otherwise, we use $\epsilon = 3\cdot 10^4$m/s and $\hat{E}=E_0/2$ when employing Eq.~\eqref{eq:vplus} below.

\section{Streamers in nitrogen}
\label{sec:nitrogen}

We first consider the parameters used in Ref.~\cite{Ebert:1997} to describe streamers in nitrogen,
\begin{equation}
	\label{eq:alpha_ebert}
	\begin{aligned}
		\alpha(E) = \alpha_0e^{-\frac{\mathcal{E}}{E}},&\hspace{.3cm}\eta = 0,\hspace{.3cm}p_{\rm q}=0 \\
	\mathcal{E} = 20\,{\rm MV/m},&\hspace{.5cm}\alpha_0^{-1}=2.3\,\mu{\rm m},\\
    \mu = 380\,{\rm cm/Vs},&\hspace{.5cm}D = \mu \mathcal{E}/\alpha_0 = 1.748\,{\rm m}^2/{\rm s},
	\end{aligned}
\end{equation}
This allows us to verify the results of the last section and to illustrate the changes as we move to parameters describing streamers in air, where attachment, photoionization, and a reduced diffusion result in a different qualitative behavior. While our main focus lies on positive streamers, we also consider negative streamers to a limited capacity. The numerical implementation used to produce the results shown below is discussed in App.~\ref{app:numerics}.

\subsection{Planar streamers}
To model planar streamers in nitrogen, we solve Eq.~\eqref{eq:fluidmodel_planar} numerically with a constant background field $E_0=\mathcal{E}$ and the same initial conditions as in Ref.~\cite{Ebert:1997}
\begin{equation}
	\label{eq:initplanar}
	n_{\rm e}(x)=n_{\rm i}(x) = 4.7\cdot 10^{18} e^{-x^2\alpha_0^2}.
\end{equation}

 Figure \ref{fig:ebert_planar} illustrates how both a positive and a negative charge front develop that move outwards from the origin. Between the charge fronts, the field is completely screened, except for a small dip at $x=0$, which we attribute to the initial ion density (note that the ions do not move). Notably, no field enhancement develops as the field always stays below $E_0$. This is an artifact of the planar geometry, which does not allow for decaying fields in front of the charge, see Eq.~\eqref{eq:eplanar}.

\begin{figure}
	\centering
	\includegraphics[width=\columnwidth]{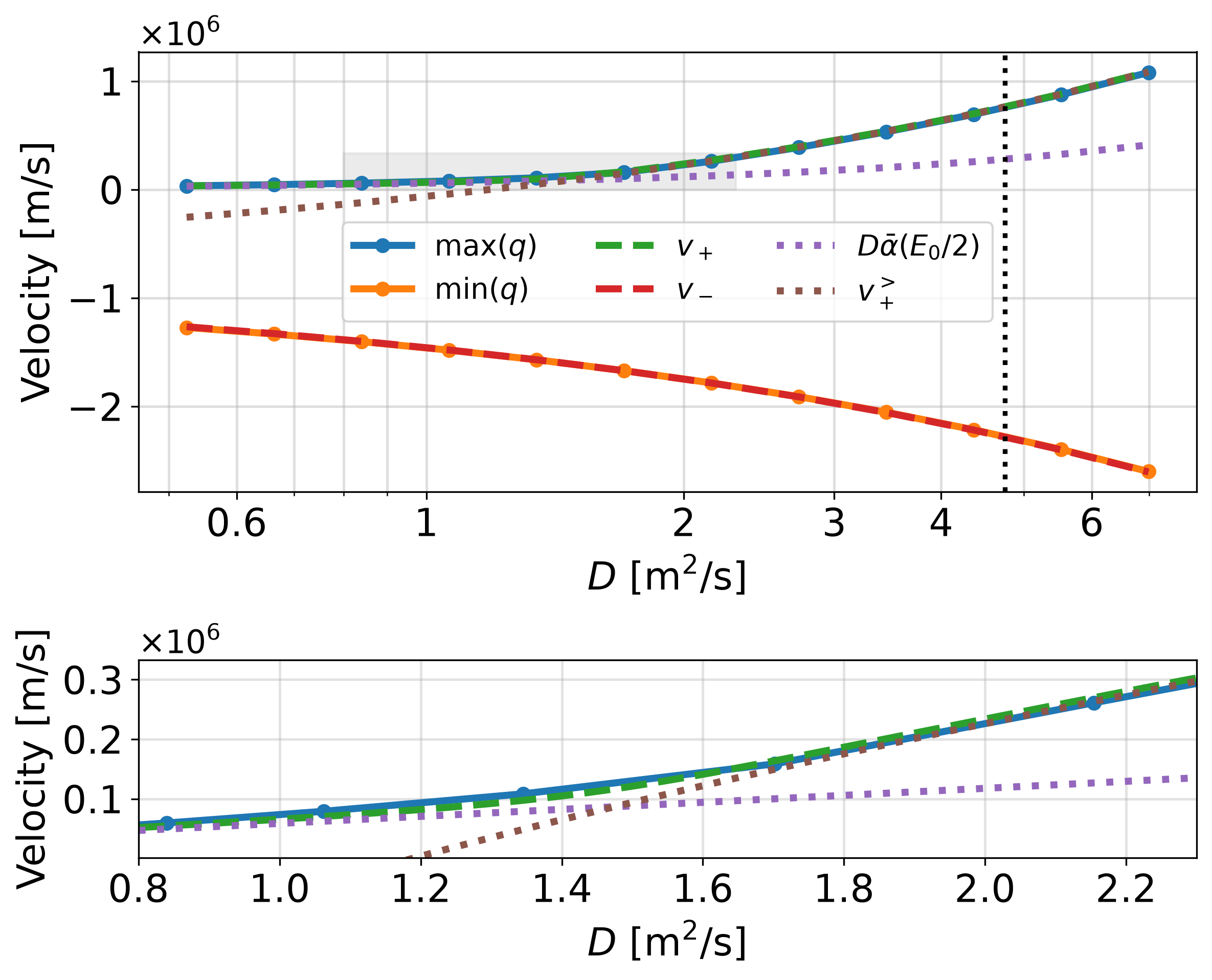}
	\caption{\label{fig:ebert_planar_sweep} Velocities of positive and negative charge fronts are shown and compared to analytical expressions. The lower panel provides an up-close view of the shaded area. The filled circles are obtained from numerically determining the evolution of the maximum and the minimum of the charge density. The velocities $v_\pm$ are given in Eqs.~\eqref{eq:vplus} and \eqref{eq:vminus}. The vertical dotted line corresponds to $D = v_{\rm d}(E_0)/\bar{\alpha}(E_0)$.}
\end{figure}
 
 The velocities of the charge fronts are shown to follow the analytical expressions given in Eqs.~\eqref{eq:vminus} and \eqref{eq:vplus}, see Fig.~\ref{fig:ebert_planar}. We note that the positive charge front moves considerably slower than the negative charge front. Figure \ref{fig:ebert_planar_sweep} illustrates how the velocities change as the diffusion coefficient changes. It shows that Eq.~\eqref{eq:vplus} provides an excellent approximation for the velocity of the positive streamer. In this case, we found that $\hat{E}\simeq E_0/2$. This is however no longer the case when $E_0\neq\mathcal{E}$.

\begin{figure*}
\centering
\includegraphics[width=.32\textwidth]{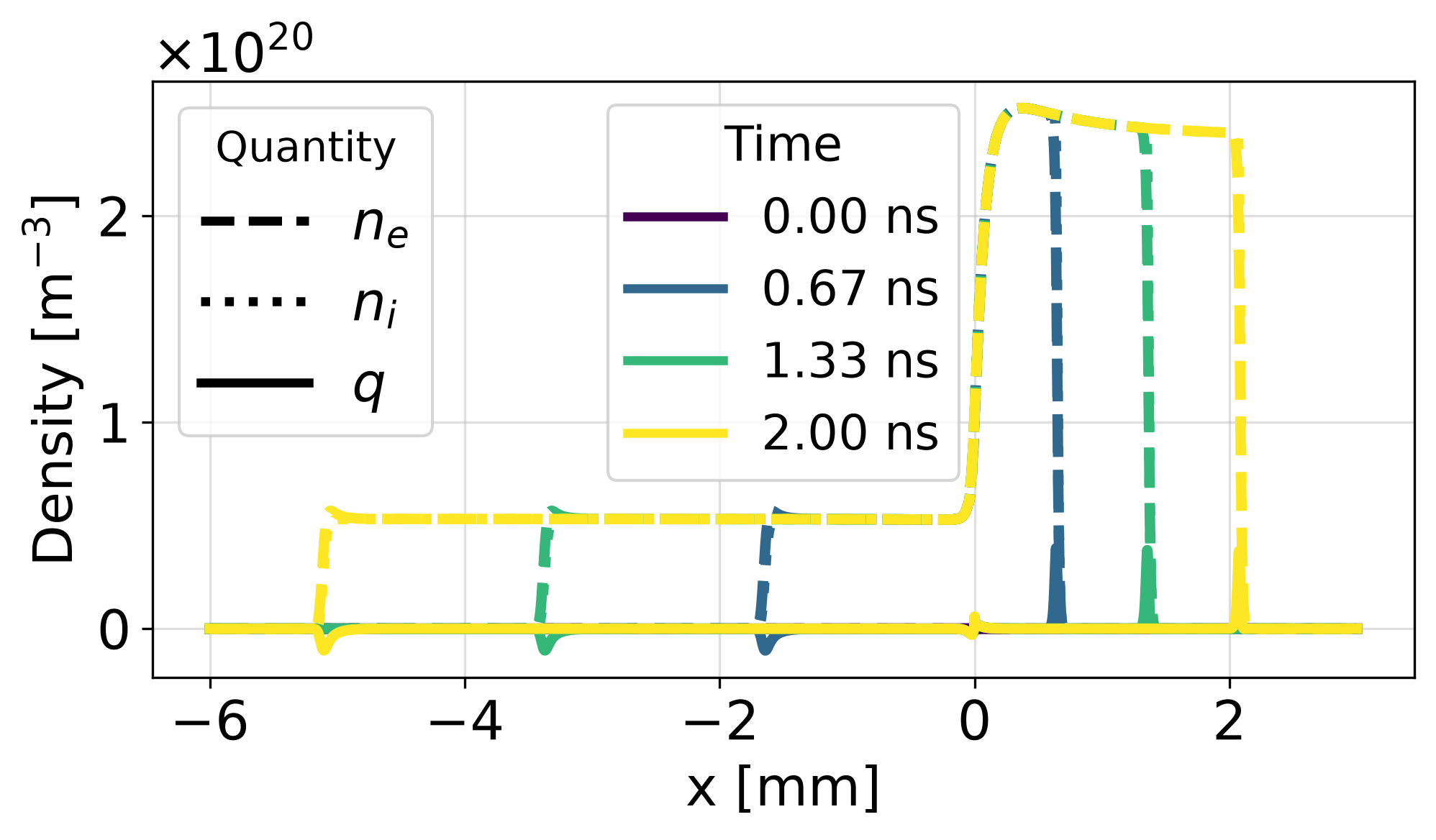}
\includegraphics[width=.32\textwidth]{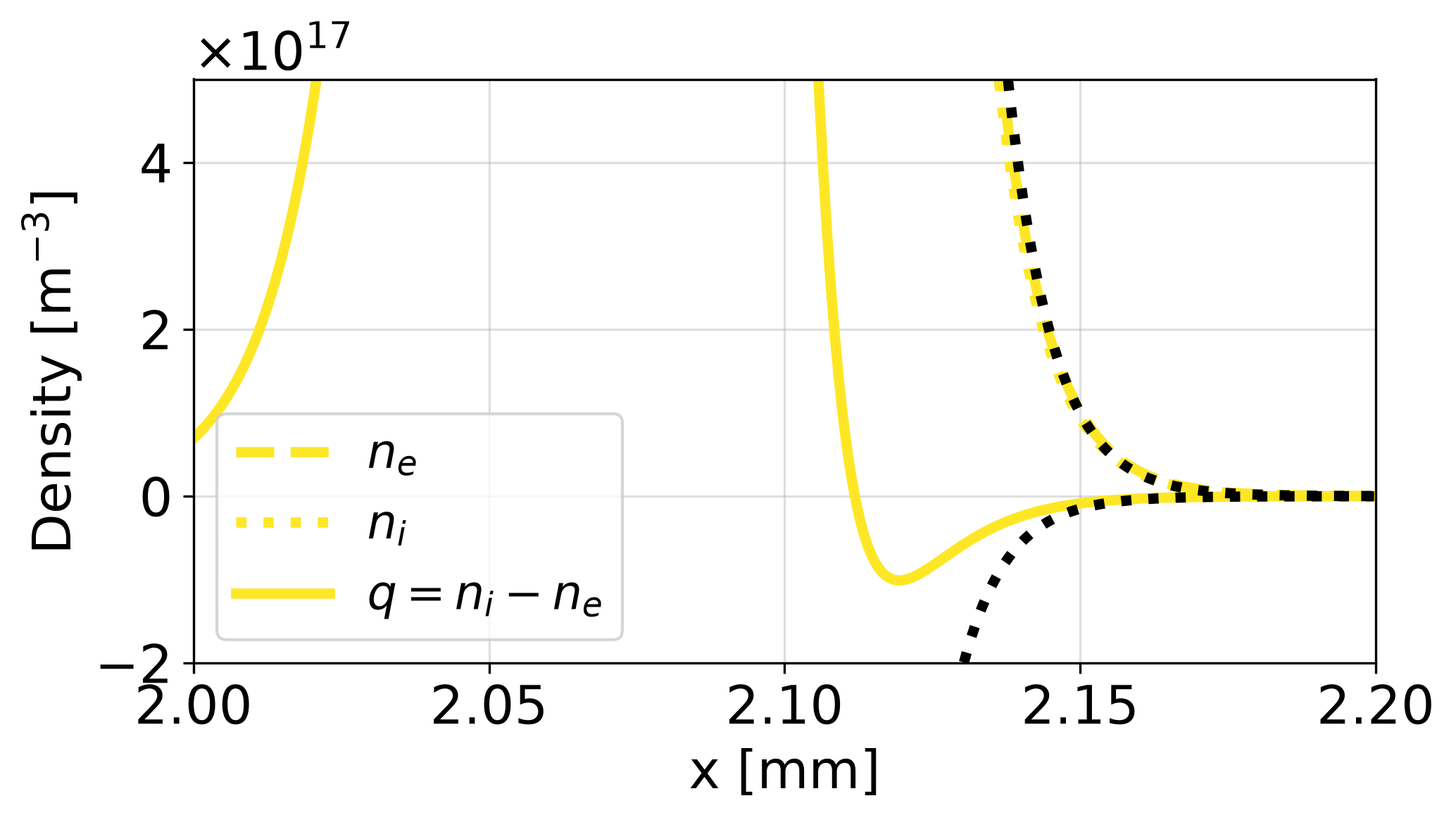}
\includegraphics[width=.32\textwidth]{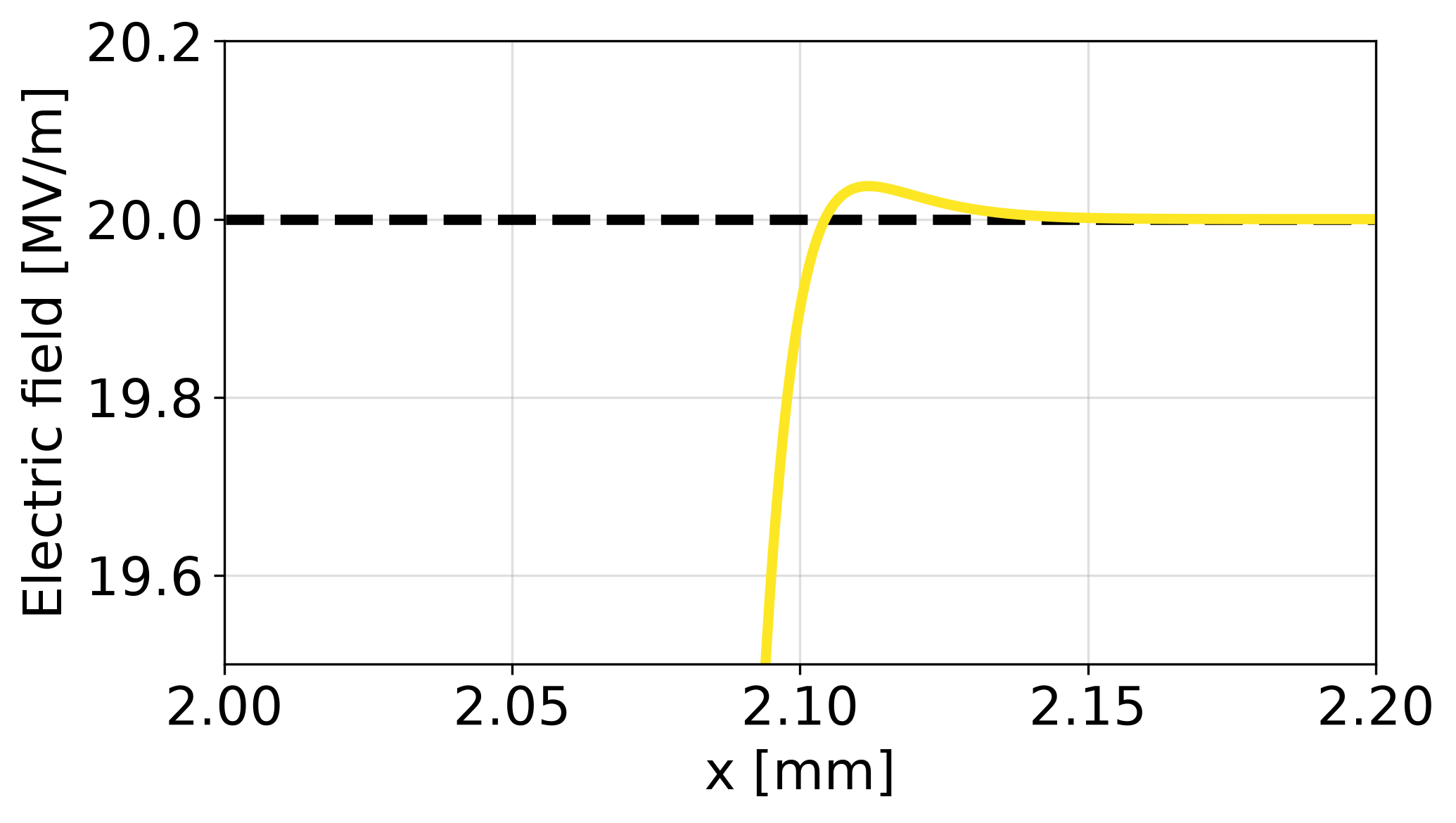}
\caption{\label{fig:ebert_planar_largeD}positive streamer for large diffusion ($D=4\mu \mathcal{E}/\alpha_0$). First panel: electron, ion, and charge density illustrating both negative and positive charge fronts. Middle panel: zoom into positive charge front. At the predominantly positive charge front, the charge takes on negative values in a small region. The dotted lines are obtained from Eqs.~\eqref{eq:neexp} and \eqref{eq:qexp} using $A$ as a fitting parameter. Right panel: The negative charge results in a slight field enhancement. The dashed line shows the background field $E_0$.}
\end{figure*}

For $D\geq v_{\rm d}(E_0)/\bar{\alpha}(E_0)$, we find that the charge asymptotically becomes negative according to Eq.~\eqref{eq:qexp}. This is illustrated in Fig.~\ref{fig:ebert_planar_largeD} for $D=4\mu \mathcal{E}/\alpha_0$. While the charge still has a large positive peak, it develops a small negative dip at the front. This induces a small field enhancement, which is however much smaller than the field enhancements observed in simulations~\cite{Luque:2008,Bagheri:2018,Francisco:2021b,Zhao:2025}.

\subsection{Spherical streamers}
\label{sec:nitrogen_spherical}

\begin{figure*}
\centering
\includegraphics[width=\textwidth]{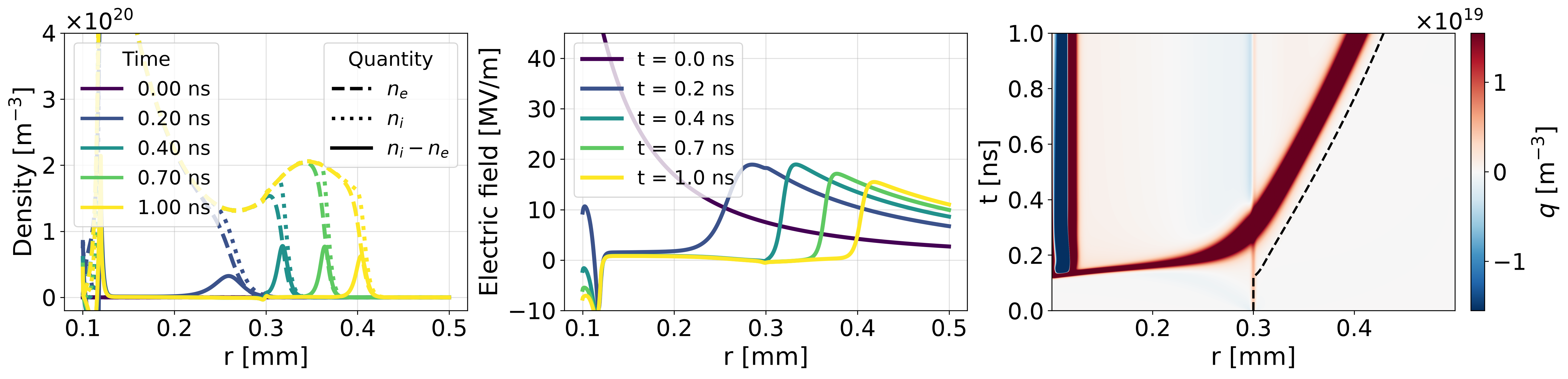}
\caption{\label{fig:ebert_spherical}Spherical streamers in nitrogen. 
Left panel: charge (solid), electron (dashed), and ion densities (dotted) for different times. Middle panel: Electric field for different times. Right panel: charge density as a function of time and space. Dashed line illustrates the position of the charge front according to the analytical velocity in Eq.~\eqref{eq:vplus}. A positive streamer with field enhancement develops and moves outward. The velocity is well captured by Eq.~\eqref{eq:vplus}. Behind the front, the electric field is screened.
}
\end{figure*}

We now turn to spherical streamers, described by Eq.~\eqref{eq:fluidmodel_spherical}. In this case, no analytical solutions for the velocities are available, because no stationarity in a co-moving frame is reached. Instead, the charge moves outward in all directions, continually diluting the streamer. To solve Eq.~\eqref{eq:fluidmodel_spherical}, we use the same parameters as in Eq.~\eqref{eq:alpha_ebert}. The initial condition is the same as for the planar front, c.f.~Eq.~\eqref{eq:initplanar}, but centered at $r_0 = 0.3\,$mm
\begin{equation}
	\label{eq:initspherical}
	n_{\rm e}(r)=n_{\rm i}(r) = 4.7\cdot 10^{18} e^{-(r-r_0)^2\alpha_0^2},
\end{equation}
with $\alpha_0$ given in Eq.~\eqref{eq:alpha_ebert}.
The background field is determined by Eq.~\eqref{eq:espherical} with $c_0 =\frac{3}{8}\mathcal{E}r_0^2$, such that the background field at the center of the initial Gaussian charge distribution is equal to $\frac{3}{8}\mathcal{E}$. The minimal radius, corresponding to the radius of the electrode is chosen to be $r_{\rm min}=0.1\,$mm.

In the spherical geometry, a positive streamer which moves away from the origin will develop for fields that point outward. Negative charges move toward the electrode at $r_{\rm min}$. To avoid a pileup of charge at $r_{\rm min}$, we consider a boundary condition that absorbs electrons at $r_{\rm min}$, as well as a recombination layer by adding the term $-\beta(r)n_{\rm i}(r)n_{\rm e}(r)$ to the second equality in Eq.~\eqref{eq:fluidmodel_spherical}, where 
\begin{equation}
\label{eq:beta}
	\beta(r)=
		\beta_0\left[1-3\left(\dfrac{r-r_{\min}}{w}\right)^{2}+2\left(\dfrac{r-r_{\min}}{w}\right)^{3}\right],
\end{equation}
for $r_{\rm min}\leq r\leq r_{\rm min}+w$,
with $\beta_0=10^{-9}\,$m$^3$/s and $w=20\,\mu$m. While a small recombination term may physically be present, see for instance the model in Ref.~\cite{Liu:2004}, we introduce it here as a numerical way of preventing the uncontrolled growth of electron and ion density at the absorbing boundary.
We expect the region close to $r_{\rm min}$ to not affect the propagating positive charge front at $r>r_0$.

As illustrated in Fig.~\ref{fig:ebert_spherical}, a positive streamer that moves outward indeed forms. In contrast to the planar case, the electron density behind the charge front, as well as the charge front itself, depend nontrivially on $r$ because the surface of a spherical streamer grows continuously.

The field behind the positive charge front is screened, similar to the planar streamer. However, since the field ahead of the streamer decays as $1/r^2$, the fixed voltage results in field enhancement: the field ahead of the charge front is significantly enhanced with respect to the field at $t=0$, in order to ensure that the voltage, i.e. the integral of the field, remains constant. In contrast to planar streamers, spherical streamers thus allow for investigating the effect of field enhancement using a one-dimensional equation that still presents a solution to the full three-dimensional model. 

As illustrated in Fig.~\ref{fig:ebert_spherical}, the maximal field drops as the streamer propagates. To quantify this, we approximate the field as
\begin{equation}
\label{eq:emaxred}
    E(r) =
    \begin{cases}
    0 & \text{if } r<r_q,\\
    E_{\rm max}(r_q)\frac{r_q^2}{r^2}\hspace{.5cm} & \text{otherwise.}
\end{cases}
\end{equation}
Here $r_q$ denotes the position of the positive charge peak at the front of the streamer. From $V=\int_0^\infty drE(r)$, we find $E_{\rm max}=V/r_q$, capturing the reduction in field enhancement as the streamer moves outward. We note that this decrease in field enhancement is an artifact of the spherical geometry considered here. Real streamers in air have a filamentary structure, such that their radius grows much more slowly with their length.

Interestingly, the positive charge front is not formed at the initial seed charge, see Fig.~\ref{fig:ebert_spherical} (right panel). Instead, seed electrons initially move towards smaller radii, where the enhanced background field results in the formation of a positive charge front. We attribute this to the strong inhomogeneity in the considered background field.

While no analytical expressions are available for the velocities of spherical streamers, we still compare the numerical charge front to $v_+$ in Eq.~\eqref{eq:vplus}. However, since the background field is not constant, we replace $E_0$ in Eq.~\eqref{eq:vplus} by the value that the electric field takes at its peak, $E_{\rm max}$. To avoid the high field values at small radii, we consider the maximum field for radii larger than $r_0$, i.e.,
\begin{equation}
    E_{\rm max} = \max_{r\geq r_0}E(r).
\end{equation}
This explains why the analytical expression only captures the propagation once the streamer passed $r_0$ in Fig.~\ref{fig:ebert_spherical}. In Eq.~\eqref{eq:vlesser} and \eqref{eq:vplus}, we further set $\hat{E} = E_{\rm max}/2$. We note that the velocity of negative streamers with field enhancement has similarly been described using $v_-$ in Eq.~\eqref{eq:vminus} while replacing $E_0$ with the maximal field~\cite{Luque:2008,Li:2012}.
Figure~\ref{fig:ebert_spherical} illustrates that employed in this way, Eq.~\eqref{eq:vplus} captures the propagation of positive spherical streamers well.

\section{Streamers in air}
\label{sec:air}
To describe streamers in air, we adopt the parameters used in Ref.~\cite{Bagheri:2018} for a pressure of $p = 1\,$bar and $T = 300\,$Kelvin,
\begin{equation}
	\label{eq:parameters_air}
	\begin{aligned}
		&\alpha(E) = \left(1.1944\cdot10^6+4.3666\cdot10^{26}/\bar{E}^3\right)e^{-\frac{2.73\cdot10^7}{\bar{E}}}\,{\rm m}^{-1},\\
	&\eta = 340.75\,\,{\rm m}^{-1},\hspace{.5cm}\bar{\alpha}=\alpha-\eta,\\
    &v(E) = 2.3987\bar{E}^{0.74}\,{\rm \frac{m}{s}},\\
    &D(E) = 4.3628\cdot 10^{-3}\bar{E}^{0.22}\,\frac{{\rm m}^2}{\rm s},\\
   & p_{\rm q} = 0.04\,{\rm bar},\\
   &\tilde{A}_1 = 1.996875\cdot 10^4\,{\rm m}^{-2},\hspace{.5cm}\tilde{A}_2 = 3.375\cdot 10^5\,{\rm m}^{-2},\\
   &\tilde{\lambda}_1 = 1.333\cdot10^{-3}\,{\rm m}\hspace{.5cm}\tilde{\lambda}_2 = 2.26\cdot10^{-4}\,{\rm m},
	\end{aligned}
\end{equation}
where $\bar{E} = E/E_{\rm r}$ with $E_{\rm r} = 1{\rm m/V}$. We define the critical field $E_{\rm c}$ as the field at which $\bar{\alpha}(E_{\rm c})=0$, such that ionization and attachment dominate at fields above and below the critical field, respectively. For the above parameters, $E_{\rm c} = 2.37$\,MV/m.

\subsection{Planar streamers}
\begin{figure*}
	\centering
	\includegraphics[width=\textwidth]{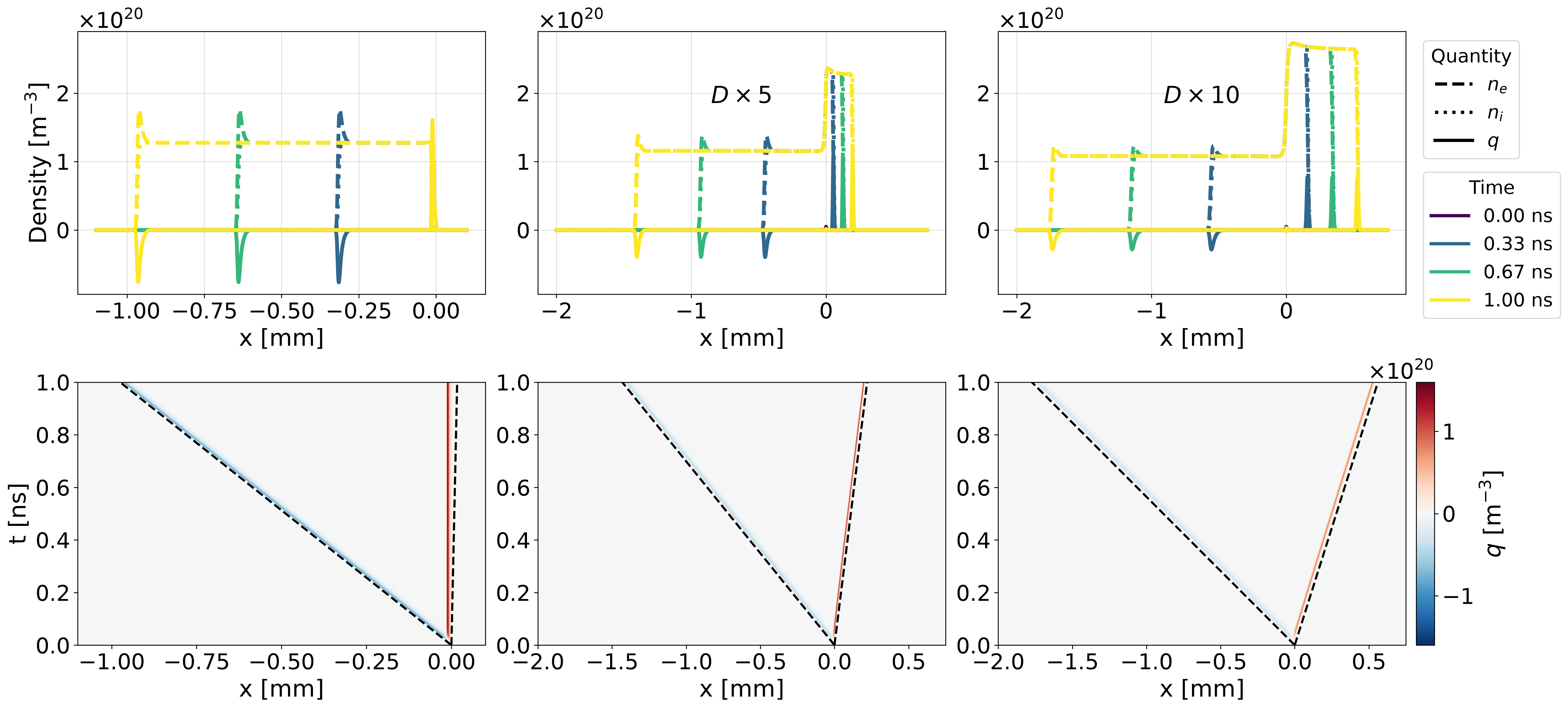}
	\caption{\label{fig:air_diffusion} Planar streamers in air without photoionization. The left column shows parameters corresponding to air. In the middle and right columns, the diffusion coefficient is enhanced by a factor of five and ten respectively. For enhanced diffusion, the behavior is very similar to streamers in nitrogen, see Fig.~\ref{fig:ebert_planar}. The reduced diffusion coefficient in air results in very slow positive streamers (note the different range in $x$ in the left column). Here: $E_0 = 20\,$MV/m, with initial conditions given by Eq.~\eqref{eq:initplanar}.}
\end{figure*}

In the absence of photoionization ($p_{\rm q}=0$), the main difference between streamers in air and streamers in nitrogen is the smaller diffusion coefficient in air, which results in a significantly smaller velocity for positive streamers in air. As illustrated in Fig.~\ref{fig:air_diffusion}, increasing the diffusion coefficient in air results in a very similar behavior for the two gases. We note that for air, $v_+$ slightly overestimates the velocity of positive streamers. We attribute this to the approximation $\hat{E}=E_0/2$ used in Fig.~\ref{fig:air_diffusion}.

\begin{figure*}
	\centering
	\includegraphics[width=\textwidth]{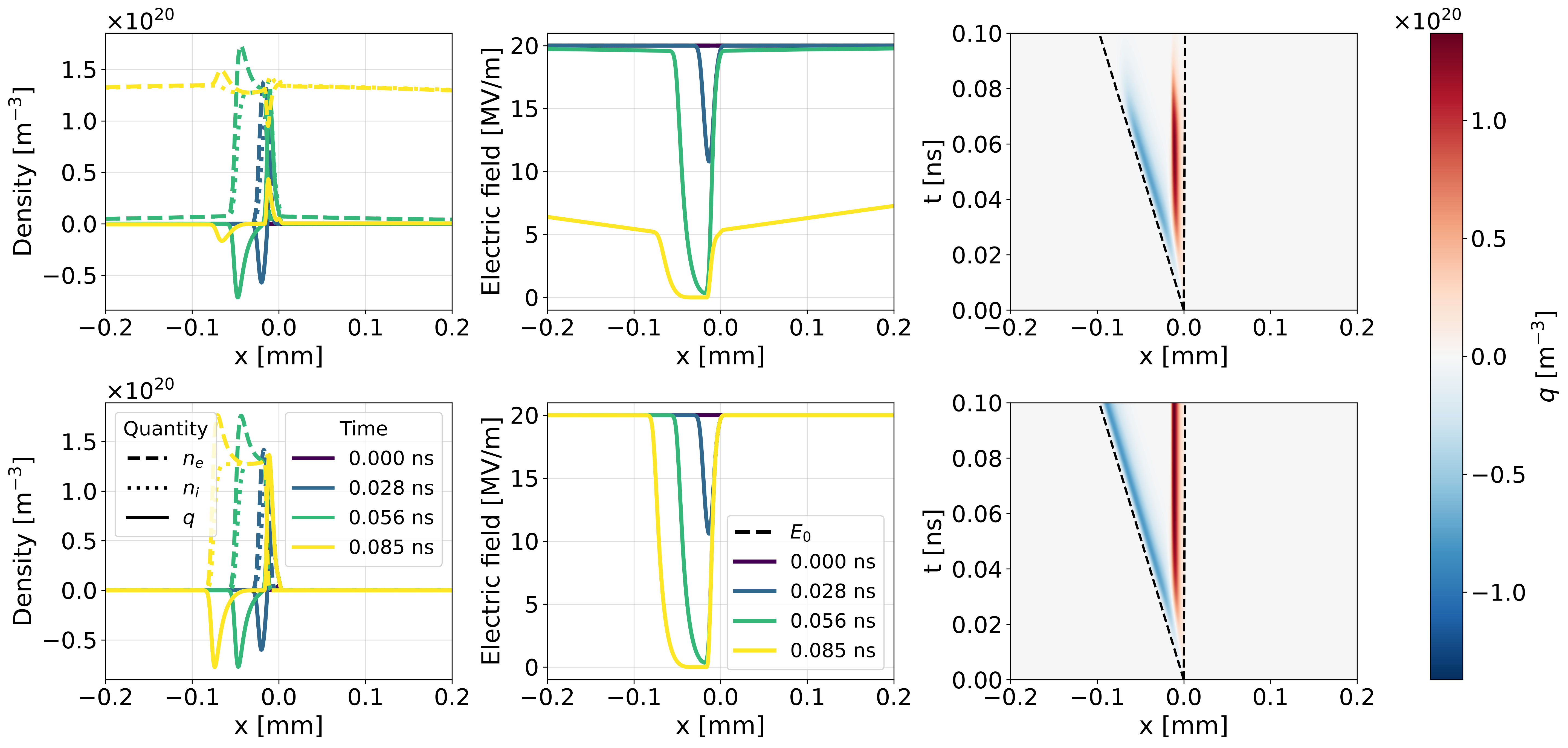}
	\caption{\label{fig:air_photoionization_strong_field} Streamer propagation with (upper row) and without (lower row) photoionization at a strong background field ($E_0=20$\,MV/m). At very short times, the photoionization only plays a minor role. As time increases, the developing streamer is engulfed by charge-neutral ionized air. Initial conditions are given by Eq.~\eqref{eq:initplanar}.}
\end{figure*}

Photoionization results in the generation of free electrons that are millimeters away from the charge fronts. At short times, a streamer forms just like in the absence of photoionization. What happens then depends on the field strength. For the strong background field considered above, $E_0=20$\,MV/m, the air around the streamer quickly ionizes due to photoionization, engulfing the streamer. This is illustrated in Fig.~\ref{fig:air_photoionization_strong_field}, which implies the generation of a conductive plasma, even though the charge fronts collapse.

\begin{figure*}
	\centering
	\includegraphics[width=\textwidth]{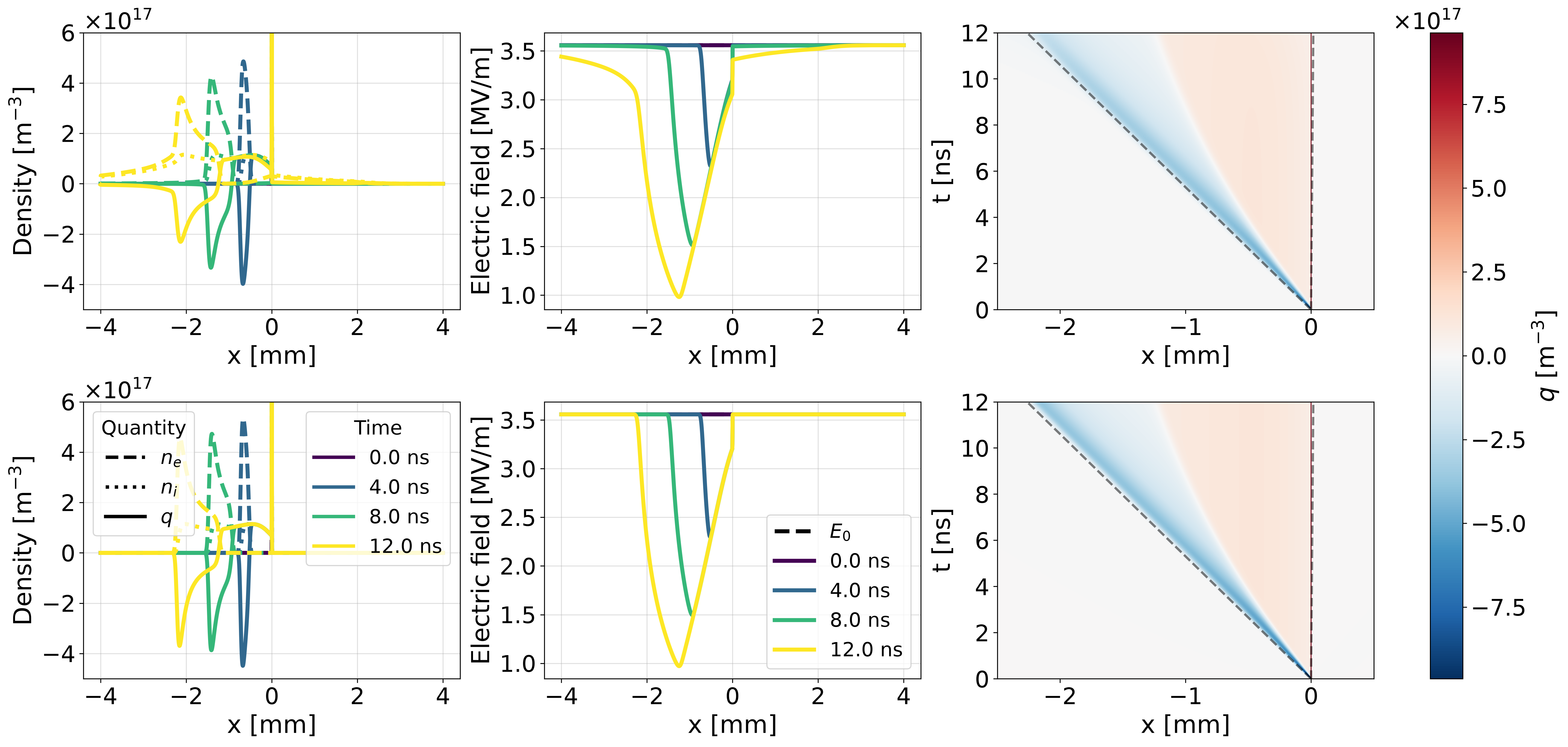}
	\caption{\label{fig:air_photoionization_weak_field} Streamer propagation with (upper row) and without (lower row) photoionization at a weak background field ($E_0=1.5E_{\rm c}$). In comparison to the strong field case, see Fig.~\ref{fig:air_photoionization_strong_field}, photoionization only plays a minor role in the formation and propagation of streamers.  Initial conditions are given by Eq.~\eqref{eq:initplanar}.}
\end{figure*}

For a weaker field of $E_0=1.5E_{\rm c}$, the streamer develops much slower and the photoionization only has a minor effect, see Fig.~\ref{fig:air_photoionization_weak_field}. We observe that the negative charge front moves away from the initial seed while the electric field is not yet fully screened. As a consequence, a growing positively charged area is left behind resulting in better screening as time passes.

In contrast to Ref.~\cite{Arrayas:2006}, we therefore find that photoionization does not have a strong effect on the velocity of the localized charge fronts characteristic for streamers. We note that Ref.~\cite{Arrayas:2006} considered times of the order of $10^{-3}\,$ns, finding charge to propagate tens of micrometer. These scales are much shorter than the ones investigated here.

\subsection{Spherical streamers}
Spherical streamers allow us to investigate the interplay between photoionization and field enhancement. Here we consider the same background field and initial conditions as in Sec.~\ref{sec:nitrogen_spherical}, see Eq.~\eqref{eq:initspherical}.

\begin{figure*}
	\centering
	\includegraphics[width=\textwidth]{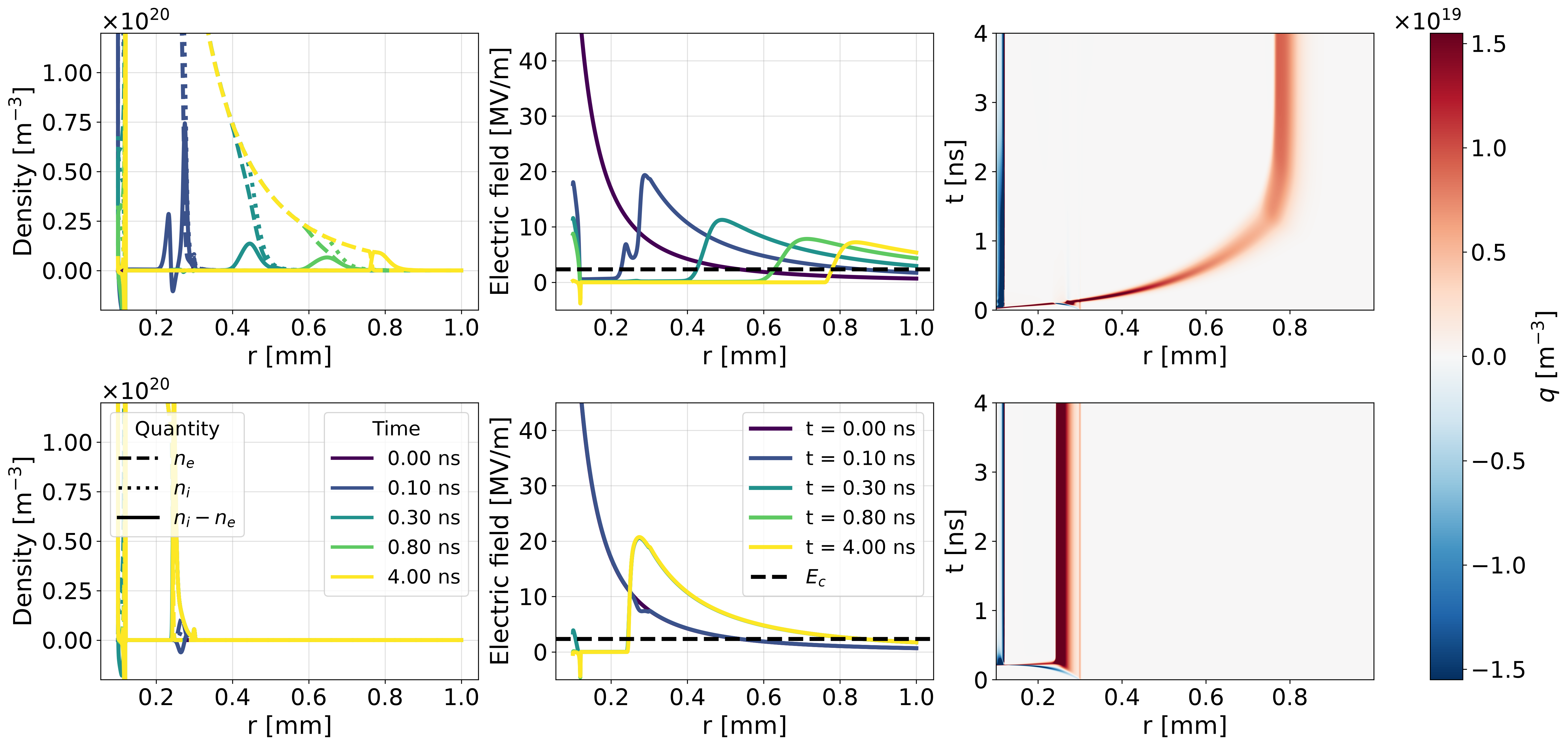}
	\caption{\label{fig:Bagheri_spherical} Propagation of positive, spherical streamer with (upper row) and without (lower row) photoionization. In the presence of photoionization, the positive streamer propagates into a region where $E_0<E_{\rm c}$. Without photoionization, the charge front does not propagate.}
\end{figure*}

As illustrated in Fig.~\ref{fig:Bagheri_spherical}, positive spherical streamers can propagate into regions where the background field $E_0$ is below the critical field. 
For the low diffusion coefficient of air, this is only possible in the presence of photoionization. Without photoionization, a positive charge front forms but remains immobile over the considered time scales, see Fig.~\ref{fig:Bagheri_spherical}. Just like for nitrogen, see Fig.~\ref{fig:ebert_spherical}, the positive charge front does not form at the location of the seed electron density. Instead, electrons created by photoionization at small radii result in the inception of a positive streamer. In the absence of photoionization, the positive charge front forms at a later time, as electrons first drift from $r_0$ to small radii.

While photoionization enables the propagation of the streamer, it stops at $r\simeq 0.8\,$mm. This stopping point is likely determined by the maximal electric field, which reduces as the spherical streamer propagates, see the discussion around Eq.~\eqref{eq:emaxred}. Since in the planar geometry, photoionization does not enable the propagation of the charge front, these results imply that a sufficient field inhomogeneity, arising from field enhancement, is required for positive streamer propagation in air.

We note that the analytical velocity in Eq.~\eqref{eq:vplus} cannot describe the propagation observed in Fig.~\ref{fig:Bagheri_spherical}. For the parameters considered here, we find $v_+(20\,{\rm MV/m}) = 0.017\,$ns/s, which is much slower than the observed propagation.

\section{Conclusions}
\label{sec:conclusions}
Considering spherical symmetry, we reduced the fluid dynamic description of streamers to one dimension. In contrast to the planar geometry investigated in Ref.~\cite{Ebert:1997}, the spherical geometry allows for field enhancement, a characteristic feature of streamers. We showed how the interplay of field enhancement and photoionization allows positive spherical streamers to propagate in air, even into regions where the electric field is below the intrinsic dielectric withstand. We thereby reproduced a characteristic property of positive streamers in air in a one-dimensional model.

In nitrogen, a higher electron diffusion allows for the propagation of positive streamers, even in the absence of photoionization. In this case, the analytic velocity derived for planar streamers also captures the propagation of spherical streamers with field enhancement. In air, where electron diffusion is too small to enable the propagation of positive streamers without photoionization, no analytic velocity for positive streamers is available. The one-dimensional description of spherical streamers provides a promising avenue to derive one.

\appendix
\section{Numerical implementation}
\label{app:numerics}

In both geometries, the equations are discretized on a uniform grid. The computational interval is
$[x_{\min}^{\rm num},x_{\max}^{\rm num}]$ for the planar geometry and $[r_{\min},r_{\max}^{\rm num}]$ for the spherical geometry. The superscript ``num'' indicates cutoff values chosen for the numerical implementation. Below, the coordinate in both geometries is denoted by $x$, with $x=r$ in spherical geometry. The discrete points in space are denoted $x_j$, with $x_j-x_{j-1}=\Delta x$, and the densities evaluated at these points are denoted $n_{{\rm e},j}=n_{\rm e}(x_j)$.

Time is discretized into intervals $\Delta t$. During each time interval, the numerical implementation performs the following steps where the densities are propagated due to...
\begin{enumerate}
    \item ...pair recombination for $\Delta t/2$,
    \item ...ionization, including photoionization for $\Delta t/2$,
    \item ...transport (drift and diffusion) for $\Delta t$,
    \item ...ionization, including photoionization for $\Delta t/2$,
    \item ...pair recombination for $\Delta t/2$.
\end{enumerate}
The pair recombination steps are only present in the spherical geometry, see the discussion around Eq.~\eqref{eq:beta}.
As the electric field is only affected by the transport step, it is updated in that step as detailed below.
In the absence of photoionization, pair-recombination and ionization are combined into a single step as discussed below.

\subsection{Pair recombination}
In the first step, only pair recombination is considered resulting in the differential equation
\begin{equation}
    \partial_t n_{{\rm e},j} =\partial_t n_{{\rm i},j} = -\beta_j n_{{\rm e},j}n_{{\rm i},j},
\end{equation}
where $\beta_j = \beta(r_j)$ (using $r$ as the coordinate since pair recombination only appears in the spherical geometry).
This equation results in the density change during time $\Delta t/2$
\begin{equation}
    \Delta n_{{\rm e},j}=\Delta n_{{\rm i},j}
=n_{{\rm e},j}n_{{\rm i},j}\frac{\left[1-e^{\beta_j(n_{{\rm i},j}-n_{{\rm e},j})\Delta t/2}\right] }
{n_{{\rm i},j}e^{\beta_j(n_{{\rm i},j}-n_{{\rm e},j})\Delta t/2}-n_{{\rm e},j}}.
\end{equation}

In the absence of photoionization, pair recombination and ionization are combined into a single step governed by the equation
\begin{equation}
    \partial_t n_{{\rm e},j} =\partial_t n_{{\rm i},j} = \bar{\alpha}_j|v_{{\rm d},j}| n_{{\rm e},j}-\beta_j n_{{\rm e},j}n_{{\rm i},j},
\end{equation}
where $\bar{\alpha}_j = \bar{\alpha}(E(x_j))$, $v_{{\rm d},j} = v_{\rm d}(E(x_j))$. In this case, the density change during the time $\Delta t/2$ is given by
\begin{equation}
  \Delta n_{{\rm e},j}
=n_{{\rm e},j}\frac{\left(e^{a_j\Delta t/2}-1\right)(\bar{\alpha}_j|v_{{\rm d},j}|-\beta_j n_{{\rm i},j})}{\bar{\alpha}_j|v_{{\rm d},j}|+\beta_j\left(n_{{\rm e},j}e^{a_j\Delta t/2}-n_{{\rm i},j}\right)},
\end{equation}
where
\begin{equation}
    a_j=\bar{\alpha}_j|v_{{\rm d},j}|-\beta_j(n_{{\rm i},j}-n_{{\rm e},j}),
\end{equation}
and $\Delta n_{{\rm i},j}=\Delta n_{{\rm e},j}$.

For numerical stability, different but equivalent analytical expressions are used for different signs of $a_j$ or for $a_j=0$, avoiding the evaluation of exponentially large numbers or the division by zero.

\subsection{Ionization, including photoionization}
In the ionization step, the governing differential equation reduces to
\begin{equation}
     \partial_t n_{{\rm e},j} =\partial_t n_{{\rm i},j} =\bar{\alpha}_j|v_{{\rm d},j}| n_{{\rm e},j}+\sum_{i}S_{j,i} n_{{\rm e},i},
\end{equation}
where $S_{j,i}$ is obtained by discretizing the integrals in Eqs.~\eqref{eq:photoion_planar} and \eqref{eq:photoion_spherical} for the planar and spherical geometries respectively.
The change in density due to ionization during the time $\Delta t/2$ is then given by a matrix exponential
\begin{equation}
    \Delta\boldsymbol{n}_{\rm e} = \Delta\boldsymbol{n}_{\rm i}= \left(e^{M \Delta t/2}-1\right)\boldsymbol{n}_{\rm e},
\end{equation}
where the vector $\boldsymbol{n}_{\rm e}$ has the entries $n_{{\rm e},j}$ (and similarly for the ions) and the matrix $M$ has elements
\begin{equation}
    M_{i,j} = \delta_{i,j}\bar{\alpha}_j|v_{{\rm d},j}|+S_{i,j}
\end{equation}

\subsection{Transport}

Ions are immobile and electron transport is written using the flux
\begin{equation}
\label{eq:flux}
  J(x)=v_{\rm d}(E(x))n_{\rm e}(x)+D(E(x))\partial_x n_{\rm e}(x).
\end{equation}
We use the Scharfetter-Gummel discretization~\cite{Scharfetter:1969}, where the flux beween two grid points is given as
\begin{equation}
  J_{j+1/2}
    =\frac{v_{{\rm d},j+1/2}\left(
        n_{{\rm e},j+1}
        -e^{-\frac{v_{{\rm d},j+1/2}\Delta x}{D_{j+1/2}}}n_{{\rm e},j}
      \right)}{1-e^{-\frac{v_{{\rm d},j+1/2}\Delta x}{D_{j+1/2}}}}
      .
\label{eq:exponential-fitted-flux}
\end{equation}
Here $v_{{\rm d},j+1/2} = v_{\rm d}(E_{j+1/2})$, $D_{j+1/2} = D(E_{j+1/2})$, and $E_{j+1/2} = [E(x_j)+E(x_{j+1})]/2$. Equation \eqref{eq:exponential-fitted-flux} is obtained by solving Eq.~\eqref{eq:flux} in the interval $[x_j,x_{j+1}]$, under the assumption that the left-hand side, as well as the drift and diffusion coefficients are constant. Numerically, a second-order expansion of Eq.~\eqref{eq:exponential-fitted-flux} in $\Delta x$ is used when the exponent is smaller than $10^{-6}$. Otherwise, the full exponential is computed.


In its discrete version, the differential equation governing the transport step for the planar geometry reads
\begin{equation}
\label{eq:dnttranps_planar}
 \frac{dn_{{\rm e},j}}{dt} =  \frac{J_{j+1/2}-J_{j-1/2}}{\Delta x}.
\end{equation}
In spherical geometry, it is
\begin{equation}
\label{eq:dnttranps_spherical}
   \frac{dn_{{\rm e},j}}{dt} =   \frac{r_{j+1/2}^{2}J_{j+1/2}
    -r_{j-1/2}^{2}J_{j-1/2}
  }{r_j^{2}\Delta r},
\end{equation}
where $r_{j\pm 1/2}=r_j\pm\Delta r/2$.
To calculate the flux at each boundary, we introduce an artificial point outside the grid where the density is set to zero. This constitutes absorbing boundary conditions and allows the same flux formula to be used at the boundary. 

The transport step is divided into substeps of duration $dt$, satisfying
\begin{equation}
    dt \leq \min\left\{\frac{0.4\Delta x}{\max_j|v_{{\rm d},j}|},\frac{0.2\Delta x^2}{\max_j D_j}\right\},
\end{equation}
where the right-hand side involves the times it takes an electron to drift or diffuse just below $\Delta x/2$. In each substep, a fourth-order Runge--Kutta
(RK4) method is used to propagate Eqs.~\eqref{eq:dnttranps_planar} and \eqref{eq:dnttranps_spherical}. 

With each update of the electron density, the field is updated as well. For the planar geometry, this is done by numerically integrating Eq.~\eqref{eq:eplanar} using $x_0 = x_{\rm max}^{\rm num}$.  
In spherical geometry, the field is reconstructed
from the net charge within radius $r_j$
\begin{equation}
\label{eq:Qj}
  Q_j=\sum_{k<j}r_k^2(n_{{\rm i},k}-n_{{\rm e},k})\Delta r+\frac{1}{2}r_j^2(n_{{\rm i},j}-n_{{\rm e},j})\Delta r.
\end{equation}
The discrete field is
\begin{equation}
\label{eq:espherical_app}
  E_j=\frac{c_0+eQ_j/\epsilon_0}{r_j^2}.
\end{equation}
The coefficient $c_0$ is recomputed to keep
$V=\int_{r_{\min}}^\infty E\,dr$ fixed. To this end, we assume that the charge density vanishes for $r>r_{\rm max}^{\rm num}$, which allows us to write
\begin{equation}
\label{eq:inte}
\begin{aligned}
    V &\simeq \sum_j \frac{c_0+eQ_j/\epsilon_0}{r_j^2}\,\Delta r+\int_{r_{\max}^{\rm num}}^\infty \frac{c_0+eQ_{\rm tot}/\epsilon_0}{r^2}dr,\\
    &=\sum_j\frac{c_0+eQ_j/\epsilon_0}{r_j^2}\,\Delta r+\frac{c_0+eQ_{\rm tot}/\epsilon_0}{r_{\max}^{\rm num}},
    \end{aligned}
\end{equation}
where $Q_{\rm tot} =\sum_{k}r_k^2(n_{{\rm i},k}-n_{{\rm e},k})\Delta r$ is the total charge. Every time the field is updated, $Q_j$ are first determined using Eq.~\eqref{eq:Qj}. Then, $c_0$ is determined using Eq.~\eqref{eq:inte}. Finally, the field is updated through Eq.~\eqref{eq:espherical_app}.

\bibliography{biblio}

\end{document}